\documentclass[conference,letterpaper]{IEEEtran}
\IEEEoverridecommandlockouts
\usepackage{cite}
\usepackage{amsmath,amssymb,amsfonts}
\usepackage{graphicx}
\usepackage{textcomp}
\usepackage{xcolor}
\usepackage{url}
\usepackage{xurl}
\usepackage{booktabs,tabularx}

\usepackage{accessibility}
\usepackage{cite}
\usepackage[hidelinks]{hyperref}

\usepackage{booktabs}
\usepackage{stfloats}
\usepackage{multirow}
\usepackage{graphicx}
\usepackage{subcaption}
\usepackage{amsmath}
\usepackage{amssymb}
\usepackage{amsthm}
\usepackage{algorithm}
\usepackage{algpseudocode}
\usepackage{xcolor}
\usepackage{url}
\usepackage{balance}
\usepackage{listings}
\usepackage{tikz}
\usepackage{enumitem}
\usepackage{colortbl}
\usepackage{stmaryrd}
\usetikzlibrary{arrows,shapes,positioning,calc}

\usepackage{float}

\newcommand{\sys}{\textsc{ShadowPatch}}

\definecolor{highlight}{RGB}{220,53,69}
\definecolor{goodgreen}{RGB}{40,167,69}
\definecolor{noteblue}{RGB}{0,102,204}
\definecolor{lightgray}{RGB}{245,245,245}

\author{
\IEEEauthorblockN{Sabbir Rahman}
\IEEEauthorblockA{\textit{School of Computing \& Informatics} \\
\textit{University of Louisiana at Lafayette}\\
Lafayette, LA, USA \\
sabbir.rahman1@louisiana.edu}
\and
\IEEEauthorblockN{Mohammad Farhad}
\IEEEauthorblockA{\textit{School of Computing \& Informatics} \\
\textit{University of Louisiana at Lafayette}\\
Lafayette, LA, USA \\
mohammad.farhad1@louisiana.edu}
\and
\IEEEauthorblockN{Shuvalaxmi Dass}
\IEEEauthorblockA{\textit{School of Computing \& Informatics} \\
\textit{University of Louisiana at Lafayette}\\
Lafayette, LA, USA \\
shuvalaxmi.dass@louisiana.edu}
}

\begin{document}

\title{ShadowPatch: Taint-Guided Structural Evasion Against Vulnerability Detection Models}


\maketitle

\begin{abstract}
ML-based vulnerability detectors provide scalable
source-code analysis, yet their predictions remain
susceptible to adversarial modifications. Prior attacks
show that code transformations can induce misclassification,
but may also alter the underlying vulnerability,
complicating the assessment of meaningful evasion.
We present \sys{}, a taint-guided structural evasion
framework that restricts transformations to regions
outside identified vulnerability-relevant code.
Using dependence-based taint analysis, \sys{} identifies
protected statements and employs genetic search over
18 structural transformations to reduce vulnerability
scores. Three complementary post-hoc checks assess
protected-region identity, edit legality, and behavioral
consistency independently of attack success.
We evaluate \sys{} against four established vulnerability
detectors (LineVul, ReVeal, IVDetect, and GraphCodeBERT)
across four C/C++ datasets (BigVul, Devign, DiverseVul,
and PrimeVul). \sys{} achieves up to 69.9\% attack
success rate, with cross-model transfer reaching 57.1\%
without target-model queries. Approximately 85\% of
generated variants satisfy both structural preservation
checks. We further investigate whether these transformation
constraints can support adversarial detection. To this
end, we propose D5, a PDG-taint-based defense that
achieves 89.8\% detection, 4.0\% false positives,
and 92.7\% F1 against previously generated variants.
These findings highlight the sensitivity of vulnerability
detectors to constrained structural transformations
and the potential of taint-aware adversarial detection.
\end{abstract}


\vspace{-0.5cm}
\section{Introduction}
\label{sec:intro}

Source code vulnerabilities remain a persistent threat
to software security. The growing scale of modern
codebases has driven the adoption of machine learning
(ML)-based vulnerability detectors, which automatically
analyze source code and identify potentially vulnerable
functions before deployment. These models employ
sequence-based~\cite{li2018vuldeepecker,russell2018automated},
graph-based~\cite{zhou2019devign,chakraborty2022reveal,
li2021ivdetect}, and transformer-based
representations~\cite{feng2020codebert,guo2021graphcodebert,
fu2022linevul}. Their reliability, however, depends on
detecting vulnerabilities even when surrounding code
structures change. Failure to do so creates opportunities
for attackers to bypass automated security checks.

This weakness can be exploited through \emph{evasion
attacks}, in which an attacker deliberately modifies
code to induce a benign prediction from a vulnerability
detector. For example, an attacker may control code
submitted through a pull request or dependency update
without controlling the security scanner that evaluates
it. The attack therefore aims to bypass vulnerability
screening while retaining the underlying flaw.
Prior work has demonstrated the susceptibility of
code models to such adversarial
modifications~\cite{yefet2020adversarial,
zhang2020generating,yang2022natural}.
Broadly, these attacks employ two strategies.
\emph{Token-level attacks} modify identifiers and
other lexical elements, whereas \emph{structural attacks}
reorganize control-flow or data-flow
representations~\cite{applis2021adversarial,
10.1145/3571786.3573016}. Structural changes are
particularly relevant because they can affect the
representations used by graph-based and transformer-based
vulnerability detectors.

However, evaluating structural evasion against
vulnerability detectors presents an important challenge.
Unlike conventional adversarial perturbations, code
transformations may alter program behavior or remove
the underlying vulnerability. A benign prediction
therefore does not necessarily establish successful
evasion~\cite{farhad2026residualriskanalysisbenign,
farhad2026hydrahybridheuristicguideddeep}. Evaluating
such attacks requires assessing both prediction changes
and preservation of vulnerability-relevant statements.

Beyond generating effective attacks, defending against
structural evasion remains challenging. Existing defenses
include adversarial training, randomized smoothing, and
input normalization~\cite{madry2018pgd,cohen2019randomized,
10.1145/3729403}, but their effectiveness against
constrained structural transformations requires further
investigation. This motivates two complementary
directions: \textit{(i) constrained structural evasion}, examining
whether transformations outside identified
vulnerability-relevant regions can evade different
detectors; and \textit{(ii) constraint-informed defense},
investigating whether these transformations provide
useful signals for adversarial detection.

\noindent\textbf{Our approach.}
We present \sys{}, a taint-guided framework that
investigates both research directions.

\textit{(i) Constrained structural evasion.}
Using dependence-based taint analysis, \sys{} partitions
each function into a protected vulnerability-relevant
region $\mathcal{T}$ and a complementary safe
transformation region $\mathcal{S}$. A genetic algorithm
searches combinations of 18 structural transformations
within $\mathcal{S}$ to reduce the detector's
vulnerability score without modifying protected
statements. Three complementary post-hoc checks assess
protected-region identity, edit legality, and behavioral
consistency independently of attack success.

\textit{(ii) Constraint-informed defense.}
The same taint-guided partition may create structural
differences between protected and transformation-eligible
regions. We investigate this signal through D5, a
PDG-taint-based classifier designed to detect
adversarial variants.

We evaluate \sys{} across four vulnerability detection
models and four C/C++ datasets. \sys{} achieves up to
69.9\% attack success rate (ASR) and 57.1\% cross-model
transfer ASR without target-model queries.
Approximately 85\% of generated variants satisfy both
structural preservation checks. Attack effectiveness
varies across models, vulnerability classes, and query
budgets. For defense, D5 achieves 89.8\% detection,
4.0\% false positives, and 92.7\% F1 against
previously generated adversarial variants.

\noindent\textbf{Contributions.}
This paper makes three main contributions:

\begin{enumerate}[leftmargin=1.8em,topsep=2pt,
itemsep=2pt,parsep=0pt]

\item \textbf{Taint-guided structural evasion.}
We introduce \sys{}, combining taint-guided
transformation constraints with genetic search over
structural modifications. Three complementary post-hoc
checks assess structural preservation and behavioral
consistency.

\item \textbf{Systematic robustness evaluation.}
We evaluate constrained structural evasion across four
models and four datasets, examining attack effectiveness,
cross-model transferability, vulnerability-class
sensitivity, and query efficiency.

\item \textbf{Constraint-informed adversarial defense.}
We propose D5, a PDG-taint-based classifier that
leverages structural differences between protected
and transformation-eligible regions to detect
adversarial variants.

\end{enumerate}

\section{Background and Threat Model}
\label{sec:background}

\subsection{Background}
ML-based vulnerability detectors analyze source code using
sequence, graph, and transformer-based representations
to predict whether a function contains a
vulnerability~\cite{li2018vuldeepecker,russell2018automated,
zhou2019devign,chakraborty2022reveal,li2021ivdetect,
feng2020codebert,guo2021graphcodebert,fu2022linevul}.
Adversarial perturbations can induce model
misclassification~\cite{szegedy2014intriguing,
goodfellow2015fgsm,madry2018pgd}. In vulnerability detection,
evasion attacks aim to make vulnerable code appear benign
while preserving the underlying vulnerability.

Prior code attacks use identifier renaming, dead-code
insertion, and control-flow restructuring~\cite{yefet2020adversarial,
zhang2020generating,yang2022natural}. Unlike feature-space
perturbations, adversarial code must remain syntactically
valid, preserve program behavior, and retain the vulnerability.
Detection models may also degrade under distribution
shift~\cite{ding2024primevul}, raising concerns about
their robustness to code modifications.
Program Dependence Graphs (PDGs) capture data and control
dependencies among program statements~\cite{yamaguchi2014joern}.
PDG-based taint analysis traces dependencies between
untrusted inputs (taint sources) and security-critical
operations (taint sinks)~\cite{10.1145/2970276.2970299}.

Building on this representation, \sys{} partitions code
into a vulnerability-relevant region $\mathcal{T}$,
containing statements identified through taint analysis,
and its complement $\mathcal{S}$, the safe transformation
region. Structural transformations are restricted to
$\mathcal{S}$ while statements in $\mathcal{T}$ remain
protected. Generated variants undergo post-hoc checks
for protected-region identity, edit legality, and
behavioral consistency.

\subsection{Threat Model}
\label{sec:threat}

\paragraph{System model}
We consider an automated vulnerability-detection pipeline that
analyzes source code at function granularity. Given a function $c$,
a detection model $f$ outputs a vulnerability score
$f(c)\in[0,1]$, thresholded at $\tau=0.5$ for classification.
The model may be sequence-, graph-, or transformer-based and
operates as a security check in pre-commit, pull-request, or
CI workflows. We focus on settings where passing this check
is required for code acceptance.

\paragraph{Attacker goal}
The attacker starts from a vulnerable function $c$ correctly
detected by the target model and constructs a variant $c^*$
that evades detection while aiming to preserve the underlying
vulnerability. The attack seeks to reduce the vulnerability
score below the detection threshold, $f(c^*)<\tau$.

\paragraph{Attacker capability}
The attacker can modify source code submitted for inspection,
such as through a malicious pull request, compromised developer
account, or dependency update. However, control over submitted
code does not imply control over the receiving project's
security checks or deployment process. The attacker cannot
modify the detection model, poison its training data, alter
the build environment, or disable the scanner. The objective
is to evade an automated security check that could otherwise
flag vulnerable code before acceptance. Successful evasion
does not guarantee that the code will pass other security
checks, be merged, or reach production.

\paragraph{Attacker knowledge and query budget}
We study black-box evasion. The attacker does not know the
target model's parameters, training data, or learned
representations. In the score-based setting, the attacker
queries the model and observes its vulnerability score,
subject to a maximum of $Q$ queries per function. In the
transfer setting, variants are generated using a source
model and evaluated against a different target model without
target-model feedback during attack generation.

\paragraph{Transformation constraints}
Although the attacker can modify submitted source code,
\sys{} restricts its transformations to the safe region
$\mathcal{S}$, outside the identified vulnerability-relevant
region $\mathcal{T}$. This restriction is intended to avoid
modifying the underlying vulnerability.

\paragraph{Non-goals}
We do not consider poisoning, model extraction, scanner or
build-system compromise, or intentionally vulnerability-repairing
transformations. We do not assume that taint analysis identifies
all vulnerability-relevant dependencies or that differential
testing covers all executions. Compilation and exploitability
are not independently established for every generated variant.

\vspace{-0.3cm}
\section{Methodology}
\label{sec:framework}


\begin{figure*}[t]
\centering
\includegraphics[width=0.80\textwidth]{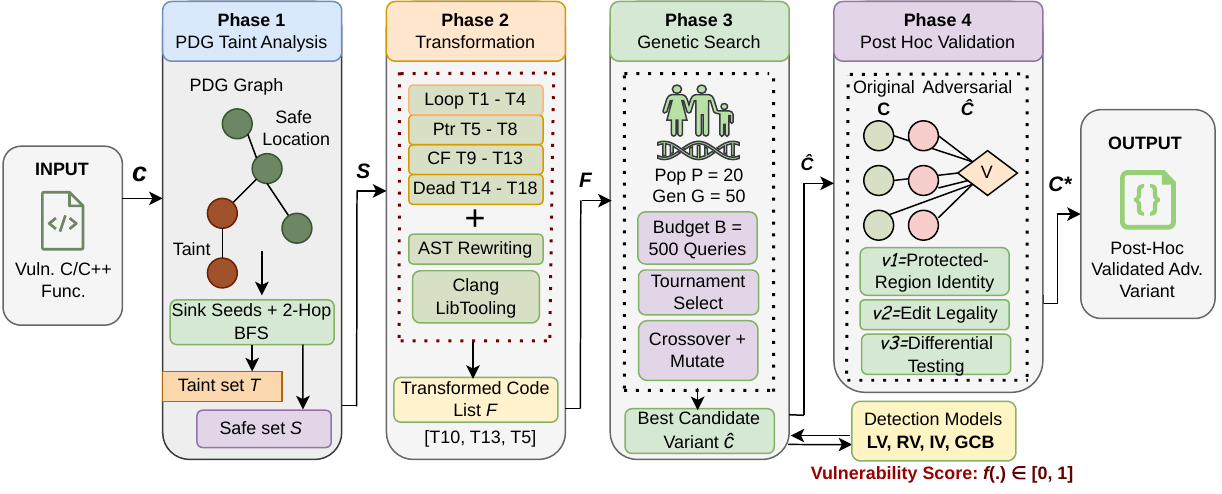}
\caption{Overview of the four-phase \sys{} framework.
Phase~1 identifies the vulnerability-relevant region
$\mathcal{T}$ and safe transformation region $\mathcal{S}$
using PDG-based taint analysis. Phase~2 applies structural
transformations within $\mathcal{S}$ using the transformation library. Phase~3 uses
detector-guided genetic search to identify an adversarial
variant. Phase~4 independently assesses preservation
through post-hoc validation.}
\label{fig:pipeline}
\vspace{-0.5cm}
\end{figure*}

\subsection{Overview}

Figure~\ref{fig:pipeline} illustrates the \sys{}
framework. Given a vulnerable function $c$ detected
by a model $f$, \sys{} searches for a structurally
modified variant $\hat{c}$ satisfying $f(\hat{c})<\tau$.
To reduce the risk of altering the underlying
vulnerability, transformations are restricted to
code outside the identified vulnerability-relevant
region.

Let $\mathcal{L}$ denote the set of program statements.
The framework consists of four phases:

\begin{itemize}
    \item \textbf{Phase~1: Taint Analysis.}
    Partition the program into the vulnerability-relevant
    region $\mathcal{T}$ and safe transformation region
    $\mathcal{S}=\mathcal{L}\setminus\mathcal{T}$.

    \item \textbf{Phase~2: Structural Transformation.}
    Employ 18 structural transformations $\mathcal{F}$
    designed to preserve program behavior and applied
    only within $\mathcal{S}$.

    \item \textbf{Phase~3: Genetic Search.}
    Search over transformation sequences using a black-box
    genetic algorithm guided by the detector's
    vulnerability score.

    \item \textbf{Phase~4: Post-hoc Validation.}
    Independently assess protected-region preservation
    and behavioral consistency of generated variants.
\end{itemize}

Algorithm~\ref{alg:shadowpatch} summarizes the \sys{} framework.

\subsection{\sys{} Framework}
\subsubsection{{\textbf{Phase 1: PDG-based taint analysis}}}
\label{sec:phase1}
\sys{} identifies candidate statements for transformation
by constructing a line-level dependence graph, where nodes
represent source lines and edges capture control-flow and
def-use dependencies~\cite{285507}. The graph is built
using Tree-sitter when parsing succeeds, with a lexical
fallback otherwise. Taint seeds are identified through calls
to predefined security-relevant functions, including
\texttt{memcpy}, \texttt{strcpy}, \texttt{malloc},
\texttt{realloc}, \texttt{fgets}, and \texttt{atoi}, while sink seeds are identified via security-sensitive operations or functions.
The taint region $\mathcal{T}$ contains lines reachable
within two hops of breadth-first traversal (BFS) from these
seeds. The remaining lines form the safe transformation
region $\mathcal{S}=\mathcal{L}\setminus\mathcal{T}$.

This analysis is heuristic rather than a sound dependence
slice: name-based seed detection, bounded traversal, and
intraprocedural analysis may miss or incorrectly include
vulnerability-relevant statements~\cite{309680}.
Thus, $\mathcal{T}$ restricts transformation locations,
while Phase~4 independently assesses preservation.
If no seed is found, $\mathcal{T}=\emptyset$, and
the entire function remains eligible for transformation.

\subsubsection{\textbf{Phase 2: Transformation Library}}
\sys{} employs a library of 18 structural transformations
$\mathcal{F}=\{\mathrm{T1},\ldots,\mathrm{T18}\}$
across four categories: loop, pointer, control-flow,
and dead-code transformations (Table~\ref{tab:transforms}).
These transformations aim to preserve the original
computation while modifying code structure and are
applied exclusively within $\mathcal{S}$.

The library covers complementary structural changes,
including loop restructuring (T1--T4), pointer aliasing
(T5--T8), control-flow modifications (T9--T13), and
dead-code transformations (T14--T18). For example,
opaque predicates introduce conditions with predetermined
outcomes, pointer transformations modify aliasing
representations, and dead-code transformations introduce
redundant computation or structure.

Transformations are implemented using Clang
LibTooling~\cite{clang_libtooling} on the abstract syntax
tree (AST). Each transformation is deterministic for a
given statement and configuration. Rather than optimizing
individual transformation parameters, Phase~3 searches
over their sequences and combinations, allowing multiple
structural changes to be applied to the same function.

\begin{table}[h]
\caption{Structural transformation library.}
\label{tab:transforms}
\centering
\scriptsize
\begin{tabular}{llp{4.6cm}}
\toprule
\textbf{ID} & \textbf{Category} & \textbf{Transformation} \\
\midrule
T1  & Loop & \texttt{for} $\rightarrow$ \texttt{while} \\
T2  & Loop & \texttt{while} $\rightarrow$ \texttt{do-while} \\
T3  & Loop & Loop unrolling (factor 2) \\
T4  & Loop & Loop splitting \\
\midrule
T5  & Pointer & Introduce pointer alias \\
T6  & Pointer & Subscript $\rightarrow$ pointer arithmetic \\
T7  & Pointer & Pointer arithmetic $\rightarrow$ subscript \\
T8  & Pointer & Split pointer declaration \\
\midrule
T9  & Control-flow & Insert unreachable \texttt{goto} \\
T10 & Control-flow & Insert opaque predicate \\
T11 & Control-flow & Negate condition \& swap branches \\
T12 & Control-flow & \texttt{switch} $\rightarrow$ \texttt{if-else} \\
T13 & Control-flow & Insert dead-code block \\
\midrule
T14 & Dead code & Rename local identifier \\
T15 & Dead code & Insert dead computation \\
T16 & Dead code & Split variable declaration \\
T17 & Dead code & Insert \texttt{volatile} counter \\
T18 & Dead code & Add redundant type cast \\
\bottomrule
\end{tabular}
\end{table}

\subsubsection{\textbf{Phase 3: Genetic Search}}
Phase 3 uses a genetic algorithm (GA) to search for
transformation sequences that reduce the target model's
vulnerability score. Each individual encodes a sequence
of transformations from $\mathcal{F}$, applied within
the safe region $\mathcal{S}$.
For a transformed candidate $\hat{c}$, fitness is defined as
\begin{equation}
\mathrm{Fitness}(\hat{c}) = 1 - f(\hat{c}),
\end{equation}
where $f(\hat{c})$ denotes the predicted vulnerability
score. Maximizing fitness therefore favors candidates
with lower vulnerability scores.
The GA maintains a population of $P=20$ individuals,
using tournament selection ($k=3$), crossover, and
mutation (probability $0.4$). Elitism retains the top
20\% of individuals across generations. The search runs
for at most $G=50$ generations, subject to a budget of
$B=500$ model queries per sample. It terminates when
a candidate satisfies $f(\hat{c})<\tau$ or the query
budget is exhausted.


\subsubsection{\textbf{Phase 4: Post-hoc Transformation Validation}}
\label{sec:validation}

Genetic search optimizes the detection-model score but
does not establish whether the resulting transformations
preserve vulnerability-relevant code or program behavior.
Therefore, Phase 4 independently evaluates generated
variants using three complementary checks, without
querying the detector. These checks assess preservation
separately from attack success.

\smallskip
\noindent\textbf{Check 1: Protected-region identity.}
For each original function $c$ and transformed variant
$\hat{c}$, we extract the statements belonging to the
protected taint region $\mathcal{T}$. We then verify
whether each protected line remains unchanged in
$\hat{c}$. Lines are matched by content rather than
position because transformations may shift line numbers.
A variant is classified as IDENTICAL if all protected
lines are retained, MODIFIED if any are missing, or
NO-REGION if no protected region is identified.

\smallskip
\noindent\textbf{Check 2: Edit legality.}
We compare $c$ and $\hat{c}$ using line-level
differencing~\cite{myers1986ond} to identify modified
or deleted lines. A variant is classified as LEGAL
if no detected edit affects the protected region
$\mathcal{T}$, and VIOLATION otherwise. This check
complements Check 1 by examining edit locations,
rather than only the presence of protected statements.

\smallskip
\noindent\textbf{Check 3: Differential testing.}
We attempt to compile and execute the original and
transformed functions using identical generated inputs
and compare their outputs \cite{mckeeman1998differential}. A variant receives PASS
when outputs agree across all exercised inputs and
FAIL when differences occur. Functions that cannot
be tested automatically due to missing project
dependencies or unsupported input types are classified
as UNSUPPORTED; compilation or execution failures
are classified as UNKNOWN. A PASS provides empirical
evidence of output consistency on the tested inputs,
but does not establish semantic equivalence.

\smallskip
\noindent\textbf{\textit{Preservation assessment.}}
Checks 1 and 2 assess whether protected statements
remain unchanged and transformations stay outside
$\mathcal{T}$. Check 3 provides additional behavioral
evidence where executable testing is feasible.
Because the evaluated datasets contain isolated functions
without complete project dependencies, differential
testing is not feasible for many variants. The first
two checks therefore provide structural preservation
evidence even when behavioral testing cannot be
completed. Together, these checks assess transformation
preservation without establishing formal semantic
equivalence or vulnerability-preservation guarantees.

\begin{algorithm}[t]
\caption{The \sys{} Attack Framework}
\label{alg:shadowpatch}
\footnotesize
\begin{algorithmic}[1]
\Require Vulnerable function $c$, detection model $f$, transform library $\mathcal{F}$,
         budget $B$, population $P$, generations $G$, threshold $\tau$
\Ensure Adversarial variant $c^*$ with $f(c^*)<\tau$ and its validation verdict, or \textsc{Fail}

\State $\mathcal{T} \gets \textsc{Taint}(c)$;\;
       $\mathcal{S} \gets \mathcal{L} \setminus \mathcal{T}$
       \Comment{Phase 1: partition function}

\State $\text{Pop} \gets \textsc{Seed}(\mathcal{F}, P)$
       \Comment{Phase 2: seed transform sequences}

\State $\hat{c} \gets c$;\; $q \gets 0$
       \Comment{initialize best candidate}

\For{$g = 1$ \textbf{to} $G$}
       \Comment{Phase 3: genetic search}
  \State Evaluate $f(\textsc{Apply}(\sigma, c, \mathcal{S}))$ for each
         $\sigma \in \text{Pop}$;\; update best $\hat{c}$;\; $q \mathrel{+}= |\text{Pop}|$
  \If{$f(\hat{c}) < \tau$ \textbf{or} $q \geq B$} \textbf{break} \EndIf
  \State $\text{Pop} \gets \textsc{Select} + \textsc{Crossover} + \textsc{Mutate}(\text{Pop})$
\EndFor

\If{$f(\hat{c}) \geq \tau$} \Return \textsc{Fail} \EndIf

\State $v_1 \gets \textsc{ProtectedRegionIdentity}(c,\hat{c})$
\State $v_2 \gets \textsc{EditLegality}(c,\hat{c},\mathcal{T})$
\State $v_3 \gets \textsc{DifferentialTesting}(c,\hat{c})$
\State $V \gets (v_1,v_2,v_3)$
       \Comment{Phase 4: post-hoc validation}
\State $c^* \gets \hat{c}$

\State \Return $(c^*,V)$
\end{algorithmic}
\vspace{-0.1cm}
\end{algorithm}
\vspace{-0.2cm}

\section{Evaluation}
\label{sec:eval}

We evaluate \sys's performance across five research questions:
\begin{itemize}
  \item \textbf{RQ1} \emph{Effectiveness.} How effectively does \sys{} evade
  state-of-the-art detection models across real-world vulnerability datasets?
  \item \textbf{RQ2} \emph{Transferability.} Do adversarial variants generated against one
    detection model transfer to different model in the black-box setting?
  \item \textbf{RQ3} \emph{Vulnerability class.} Which CWE categories are
    most susceptible to evasion, and what structural properties explain this?
  \item \textbf{RQ4} \emph{Query efficiency.} How does attack success vary with oracle query budget ($B$), and when does genetic search saturate?
  \item \textbf{RQ5} \emph{Defensibility.} How effective are existing defenses
and our proposed structural defense \textbf{D5} against \sys{}, and what properties must robust defenses capture?
\end{itemize}

\subsection{Experimental Setup}

\noindent \textbf{Datasets.}
We evaluate \sys{} on four C/C++ vulnerability datasets
(Table~\ref{tab:datasets}), each split 70/15/15 into
training, validation, and test sets~\cite{fu2022linevul,chakraborty2022reveal}.
The datasets vary in size, vulnerability prevalence,
and labeling methodology, covering diverse vulnerability
types and coding styles. Vulnerable samples range from
6,968 (PrimeVul) to 18,945 (DiverseVul), with prevalence
between 3.0\% and 43.5\%. These differences support
evaluation across varied data distributions, although
results should be interpreted in light of each dataset's
construction and label quality. For each model, we attack all vulnerable functions in the
15\% held-out test portion of each dataset that are initially classified as vulnerable by the model.

\begin{table}[h]
\centering
\setlength{\tabcolsep}{2.8pt}
\caption{Datasets with its Raw size and number of vulnerable samples used for evaluation.}
\label{tab:datasets}
\footnotesize
\begin{tabular}{lccc}
\toprule
Dataset & Source & Raw & Used (\%) \\
\midrule

DiverseVul \cite{chen2023diversevul} & Sec. reports+commits & 3,30,492 & 18,945 (\textbf{5.7\%})\\
PrimeVul \cite{ding2024primevul} & Auto. label+manual val & 2,35,768 & 6,968 (\textbf{3.0\%})\\
BigVul \cite{fan2020bigvul} & GitHub (CVE) & 2,17,007 & 10,895 (\textbf{5.0\%})\\
Devign \cite{zhou2019devign} & FFmpeg/QEMU/etc & 27,318 & 11,888 (\textbf{43.5\%})\\

\bottomrule
\end{tabular}
\end{table}


\smallskip
\noindent \textbf{Target Models.}
We evaluate four representative detection model families: LineVul (CodeBERT, 125M), ReVeal (Bi-GGNN, 1.28M), IVDetect (PDG-GNN, 1M), and GraphCodeBERT (125M). We use publicly released checkpoints where available; otherwise, models are fine-tuned with AdamW for 5 epochs using learning rate $2{\times}10^{-5}$.

\smallskip
\noindent \textbf{Attack Configuration.} Unless stated otherwise, \sys{} uses population size $P{=}20$, maximum generations $G{=}50$, mutation rate $p_m{=}0.4$, and query budget $B{=}500$ per function, chosen as a balanced configuration. In the query-based setting, the attacker observes only the detection model score $f(c)\in[0,1]$, which is used as the genetic-search fitness. Experiments run on a Tesla V100 16\,GB GPU with 8 CPU cores and 64\,GB RAM; the random seed is fixed to 42.

\smallskip
\noindent \textbf{Evaluation metrics.}
Let $\mathcal{D}$ denote the set of vulnerable test functions that are
correctly detected by the target model, i.e., $f(c) \geq \tau$ (with $\tau=0.5$).
All attack metrics are computed over $\mathcal{D}$.

\textit{Attack success rate (ASR)} measures the fraction
of correctly detected vulnerable functions in
$\mathcal{D}$ for which an adversarial variant
$\hat{c}$ satisfies $f(\hat{c})<\tau$.
ASR reflects prediction-based evasion; vulnerability
preservation and behavioral consistency are assessed
separately through post-hoc validation.

\textit{Query efficiency} is measured by \texttt{AvgQ} (average number of model queries per sample, including failed attempts) and ASR under varying query budgets. Attack strength is assessed using the \texttt{probability shift}, defined as the average reduction in the detection model's score following adversarial modification, $f(c)-f(\hat{c})$.


For defense evaluation, we report the \texttt{adversarial detection rate} (i.e., the fraction of adversarial variants correctly flagged) and the \texttt{false positive rate} on clean code. 


\smallskip
\noindent \textbf{Baselines.}
We compare \sys{} with four evasion baselines
(Table~\ref{tab:baselines}). ALERT~\cite{yang2022natural}
uses identifier renaming and search-based optimization,
while MHM~\cite{zhang2020generating} uses
Metropolis--Hastings sampling with temperature $T=1.0$,
chain length 100, and acceptance probability
$\min(1,e^{\Delta f/T})$.
We also include two structural baselines.
\textit{Dead+Rename} applies one dead-code insertion
(T13) followed by one identifier rename (T14), requiring
two oracle queries. \textit{Random Search} selects a
transformation uniformly from $\{T1,\ldots,T18\}$
at each query, without maintaining transformation sequences
or using genetic guidance. ALERT and MHM represent
established code evasion methods, while the structural
baselines help assess the benefits of \sys{}'s
transformation strategy and guided search.

\begin{table}[t]
\centering
\caption{Attack baselines used in the evaluation of \sys{}.}
\label{tab:baselines}
\footnotesize
\setlength{\tabcolsep}{4pt}
\begin{tabular}{lll}
\toprule
 Attack Baseline & Level & Search \\
\midrule
 ALERT~\cite{yang2022natural} & Token & Greedy \\
 MHM~\cite{zhang2020generating} & Token & MCMC \\
 Dead+Rename & Structural+Token & Deterministic \\
 Random Search & Structural+Token & Random (no seq.) \\
\bottomrule
\end{tabular}
\vspace{-0.3cm}
\end{table}

All baselines are re-implemented and evaluated under identical conditions, including the same detected-sample pool, oracle interface, and query budget, to ensure a fair comparison.

\indent\textit{\textbf{Terminology note.}} Throughout the evaluation, the \textit{test set} refers to the 15\% held-out portions of the four datasets, which collectively form the common test set. All five research questions draw their evaluation samples from this test set, subject to the eligibility criteria of each experiment.

\subsection{RQ1: Effectiveness of \sys{}}
To measure effectiveness, we evaluate \sys{} against baselines across four detection models (LineVul, ReVeal, IVDetect, and GraphCodeBERT (GCB)) and four datasets, using attack success rate (ASR) and average oracle queries (AvgQ) as metrics (Table \ref{tab:comparison_split}). 



\textbf{Finding 1: Attack effectiveness and query efficiency across models and datasets.}
\sys{} achieves its strongest attack performance against the transformer-based detectors, particularly LineVul and GCB. On LineVul, it achieves the highest ASR across all four datasets: BigVul (23.4\%), Devign (69.9\%), DiverseVul (41.7\%), and PrimeVul (34.2\%), peaking on Devign. Similarly, on GCB, it achieves the highest ASR on all four datasets (11.0\%, 37.0\%, 10.3\%, and 19.8\%, respectively). These results are particularly notable given the strong clean detection performance of LineVul and GCB (F1 scores of 79.2\% and 80.4\%, respectively; Table~\ref{tab:clean}). In terms of query efficiency, \sys{} requires 71 queries on LineVul and 133 on GCB for Devign, compared with 168 and 203, respectively, for ALERT. However, query requirements vary across datasets, with higher costs on DiverseVul for LineVul (441 queries). Overall, these results suggest that the taint-guided structural transformations can effectively evade strong transformer-based detectors, although the query requirements depend on the detector and dataset.


\textbf{Finding 2: Mixed attack effectiveness on graph-based models.}
In contrast to LineVul and GCB, \sys{} achieves lower and more variable ASR against ReVeal and IVDetect, with ALERT outperforming it across all datasets. For ReVeal, ALERT achieves higher ASR on BigVul (15.4\% vs.\ 11.1\%), Devign (63.6\% vs.\ 31.8\%), DiverseVul (8.3\% vs.\ 2.3\%), and PrimeVul (11.5\% vs.\ 1.1\%). A similar pattern holds for IVDetect, although the gap is narrow on BigVul (6.4\% vs.\ 6.1\%) and substantially wider on Devign (67.1\% vs.\ 17.1\%). MHM exceeds \sys{} only on DiverseVul and PrimeVul for ReVeal (2.5\% and 1.4\% vs.\ 2.3\% and 1.1\%, respectively) and on DiverseVul for IVDetect (1.8\% vs.\ 1.6\%). Despite lower ASR, \sys{} requires substantially fewer oracle queries than ALERT across both models and all datasets. For example, on ReVeal, AvgQ ranges from 21--51 for \sys{} compared with 163--402 for ALERT. These results highlight the sensitivity of attack effectiveness to the target architecture, with ALERT consistently outperforming \sys{} on ReVeal and IVDetect despite requiring substantially more oracle queries. Moreover, Dead+Rename and Random Search, despite combining
structural and token-level transformations, achieve substantially lower ASR than \sys{}, highlighting the importance of transformation selection and search strategy.\\


\noindent\fcolorbox{cyan!50!black}{cyan!15}{
\centering
\small
\parbox{0.96\linewidth}{
\textbf{RQ1 Summary.}
\sys{} achieves the highest ASR across all four datasets for LineVul and GCB, while ALERT consistently outperforms it on ReVeal and IVDetect. MHM exceeds \sys{} only on DiverseVul and PrimeVul for ReVeal and on DiverseVul for IVDetect. These results suggest that structural and token-level evasion methods have complementary effectiveness across detection architectures. However, \sys{} requires substantially fewer oracle queries than ALERT on ReVeal and IVDetect, highlighting a trade-off between attack effectiveness and query efficiency.
}}


\begin{table}[t]
\caption{ASR (\%) and average oracle queries (AvgQ) across four datasets and four detection models. Each cell reports ASR (AvgQ).}
\label{tab:comparison_split}
\centering
\footnotesize
\setlength{\tabcolsep}{2.2pt}
\renewcommand{\arraystretch}{1.05}

\begin{tabular}{@{}llcccc@{}}
\toprule
\multirow{2}{*}{\shortstack{\textbf{Attack}\\\textbf{Method}}} &
\multirow{2}{*}{\textbf{Model}} &
\multicolumn{4}{c}{\textbf{Dataset}} \\
\cmidrule(lr){3-6}
& & \textbf{BigVul} & \textbf{Devign} & \textbf{DiverseVul} & \textbf{PrimeVul} \\
\midrule

\multirow{4}{*}{MHM~\cite{zhang2020generating}}
& LineVul   & 5.1(100) & 25.9(100) & 11.2(100) & 9.3(100) \\
& ReVeal    & 1.9(100) & 14.0(100) & \textbf{2.5}(100) & \textbf{1.4}(100) \\
& IVDetect  & 0.8(100) & 13.3(100) & \textbf{1.8}(100) & 0.3(100) \\
& GCB       & 2.3(100) & 26.0(100) & 9.3(100) & 8.7(100) \\
\midrule[0.5pt]

\multirow{4}{*}{ALERT~\cite{yang2022natural}}
& LineVul   & 11.5(248) & 55.5(168) & 14.5(163) & 28.2(321) \\
& ReVeal    & \textbf{15.4}(286) & \textbf{63.6}(217) & \textbf{8.3}(163) & \textbf{11.5}(402) \\
& IVDetect  & \textbf{6.4}(335) & \textbf{67.1}(245) & \textbf{4.5}(162) & \textbf{4.3}(410) \\
& GCB       & 6.0(262) & 36.7(203) & 3.7(163) & 15.9(348) \\
\midrule[0.5pt]

\multirow{4}{*}{Dead+Rename}
& LineVul   & 0.0(2) & 0.0(2) & 1.0(2) & 0.0(2) \\
& ReVeal    & 1.9(2) & 8.4(2) & 0.5(2) & 0.3(2) \\
& IVDetect  & 0.5(2) & 0.6(2) & 0.5(2) & 0.3(2) \\
& GCB       & 0.6(2) & 1.6(2) & 0.0(2) & 3.0(2) \\
\midrule[0.5pt]

\multirow{4}{*}{Random Search}
& LineVul   & 2.9(98) & 17.3(86) & 5.7(100) & 6.6(95) \\
& ReVeal    & 11.1(89) & 29.0(74) & 1.0(99) & 1.0(99) \\
& IVDetect  & 4.8(96) & 14.6(88) & 1.0(99) & 0.3(100) \\
& GCB       & 4.8(96) & 20.9(85) & 10.2(100) & 11.7(91) \\
\midrule[0.5pt]

\multirow{4}{*}{\textbf{\sys{}}}
& LineVul   & \textbf{23.4}(132) & \textbf{69.9}(71) & \textbf{41.7}(441) & \textbf{34.2}(106)\\
& ReVeal    & 11.1(21) & 31.8(51) & 2.3(21) & 1.1(21) \\
& IVDetect  & 6.1(72)  & 17.1(36) & 1.6(21) & 1.3(91) \\
& GCB       & \textbf{11.0}(171) & \textbf{37.0}(133) & \textbf{10.3}(112) & \textbf{19.8}(136) \\

\bottomrule
\end{tabular}
\end{table}

\begin{table}[t]
\centering
\setlength{\tabcolsep}{4pt}
\caption{Clean (unattacked) detection performance (\%) across models on the test set. AUC is computed over the full score range.}
\label{tab:clean}
\footnotesize
\begin{tabular}{lccccc}
\toprule
Model & Acc & Prec & Rec & F1 & AUC \\
\midrule
LineVul        & 79.1 & 78.5 & 80.0 & \textbf{79.2} & \textbf{0.899} \\
ReVeal         & 72.3 & 72.9 & 70.8 & 71.8 & 0.816 \\
IVDetect       & 72.4 & 72.6 & 71.7 & 72.2 & 0.825 \\
GraphCodeBERT  & 79.8 & 78.0 & 82.9 & \textbf{80.4} & \textbf{0.907} \\
\bottomrule
\end{tabular}
\end{table}




\subsection{RQ2: Transferability}
\label{trans:summary}

While RQ1 evaluates score-based black-box evasion against the model guiding the search, RQ2 examines whether adversarial variants crafted using one model can evade a different target model without using its feedback during attack generation.
Table~\ref{tab:transfer} reports transfer ASR on the test set. For each source--target pair $(A,B)$, the source model $A$ guides the generation of adversarial variants for vulnerable functions correctly detected by target model $B$. The resulting variants are then evaluated on $B$ without using its feedback to guide the attack. Transfer ASR is the fraction of $B$'s detected vulnerable samples for which the resulting variant evades detection, i.e., satisfies $f_B(\hat{c}) < \tau$. Thus, each column is evaluated over the target model's own detected-vulnerable sample pool. Diagonal entries report within-model ASR, and off-diagonal entries measure cross-model transfer.



\noindent \textbf{Finding 1: Substantial cross-model transfer.} 
\sys{} achieves up to 57.1\% transfer ASR (IVDetect$\to$ReVeal) and 52.4\% (GraphCodeBERT$\to$LineVul), demonstrating that variants crafted using one source model can evade other target models without querying them. Transfer ASR ranges from 6.3\% to 57.1\% across off-diagonal source--target pairs, indicating that transferability depends strongly on the source--target model combination. 


\noindent \textbf{Finding 2: Transfer is asymmetric.} 
Transferability is direction-dependent. For example, GraphCodeBERT$\to$LineVul achieves 52.4\% transfer ASR, whereas the reverse direction (LineVul$\to$GraphCodeBERT) achieves only 15.9\%. This demonstrates that successful transfer in one direction does not imply comparable effectiveness in the reverse direction.\\

\noindent\fcolorbox{cyan!50!black}{cyan!15}{
\parbox{0.97\linewidth}{
\small
\textbf{RQ2 Summary.}
\sys{} achieves up to 57.1\% query-free cross-model transfer, demonstrating that adversarial variants crafted against one model can evade different target models without target-model queries. However, transferability is neither uniform nor reciprocal; its effectiveness depends strongly on the source--target model pair.}}

\begin{table}[t]
\centering
\setlength{\tabcolsep}{4pt}
\caption{Transfer ASR (\%) across source--target model pairs. Rows indicate the source model guiding adversarial variant generation; columns indicate the target model used for evaluation. Off-diagonal entries report cross-model transfer without target-model feedback during attack generation.}
\label{tab:transfer}
\footnotesize
\begin{tabular}{lrrrr}
\toprule
Source model  $\downarrow$ / Target model $\rightarrow$ & LV & RV & IV & GCB \\
\midrule
LineVul (LV)       & \textbf{31.3} & 25.4 & 18.3 & 15.9 \\
ReVeal (RV)       & 20.0 & \textbf{8.5} & 46.7 & 10.0 \\
IVDetect (IV)     & 38.1 & \textbf{57.1} & \textbf{5.7} & 19.0 \\
GraphCodeBERT (GCB) & \textbf{52.4} & 17.5 & 6.3 & \textbf{15.3} \\
\bottomrule
\end{tabular}
\end{table}

\subsection{RQ3: Evasion Across Vulnerability Classes}
\begin{figure}[t]
\centering
\includegraphics[width=\linewidth]{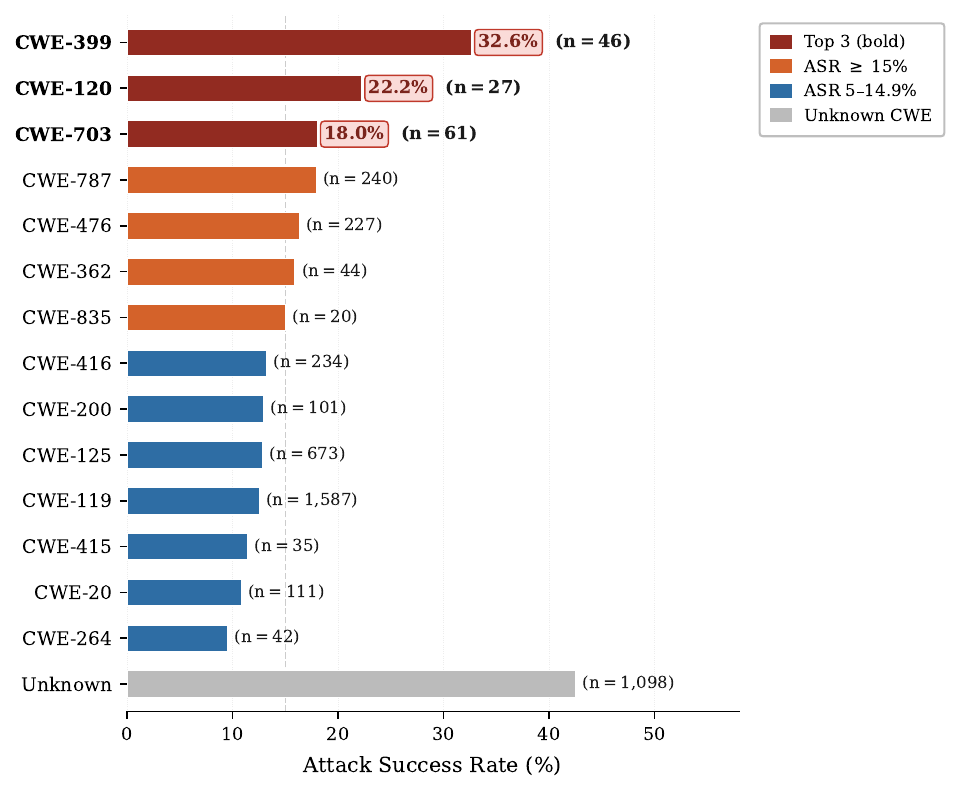}
\caption{Per-CWE ASR for LineVul across the 15 most
frequent labeled CWEs ($n \geq 20$) and the Unknown
category. Orange denotes ASR $\geq 15\%$, with the
three highest-ASR labeled CWEs highlighted in dark red
(values shown). Blue denotes ASR of 5--14.9\%,
and gray represents the Unknown category.}
\label{fig:cwe}
\end{figure}

While RQ1 reports cumulative ASR, evasion effectiveness
may differ across vulnerability classes. We examine
CWE-level ASR on the test set to assess this variation.
Figure~\ref{fig:cwe} presents per-CWE ASR for LineVul,
covering the 15 most frequent labeled CWEs
($n \geq 20$) and the Unknown category.


\smallskip
\noindent \textbf{Finding 1: Evasion effectiveness varies across vulnerability classes.}
Among labeled CWEs, CWE-399 (32.6\%), CWE-120 (22.2\%), and CWE-703 (18.0\%) exhibit the highest ASRs for LineVul, whereas several other CWEs have considerably lower ASRs. These results suggest that susceptibility to structural evasion varies across vulnerability classes, with \sys{} showing limited effectiveness against certain classes.

\noindent \textbf{Finding 2: Evasion effectiveness may depend on structural flexibility.}
Higher ASR may reflect greater flexibility in modifying code within the safe transformation region $\mathcal{S}$, whereas vulnerability classes with lower ASR may offer fewer opportunities for such transformations. Since taint-region and safe-region sizes were not analyzed by CWE, this remains a plausible explanation rather than an empirically established relationship.


\noindent\textbf{Additional observation.}
The \emph{Unknown} category represents a substantial fraction of samples and exhibits an ASR of 42.5\%. Since it includes vulnerabilities without resolved CWE labels, its high ASR should not be attributed to a single vulnerability class but may reflect variation across the grouped samples.\\

\noindent\fcolorbox{cyan!50!black}{cyan!15}{
\parbox{0.97\linewidth}{
\small
\textbf{RQ3 Summary.}
Susceptibility to structural evasion varies across
vulnerability classes, with higher ASR for certain CWEs.
This pattern is consistent with the hypothesis that
flexibility within $\mathcal{S}$ influences evasion.
}}


\subsection{RQ4: Query Efficiency}

\begin{figure}[t]
\centering
\includegraphics[width=0.4\textwidth]{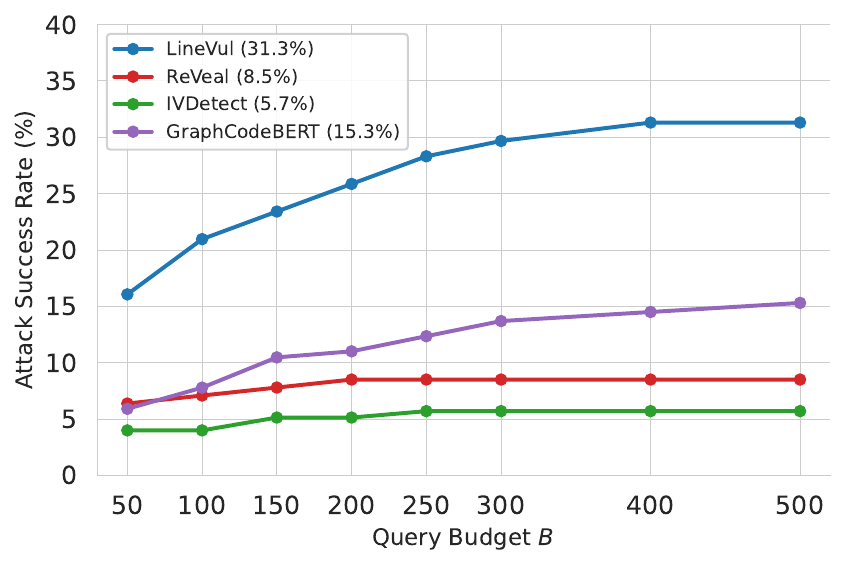}
\caption{Cumulative ASR (\%) vs query budget $B$ for four
detection models on the test set. Each point represents
the fraction of initially detected vulnerable samples successfully
evaded within the specified query budget.}
\label{fig:budget}
\end{figure}

We evaluate the query efficiency of \sys{} by measuring cumulative
ASR across query budgets $B$, where $B$ denotes the maximum number
of model queries allowed per sample. Figure~\ref{fig:budget}
presents the results for four detection models on the test
set where each point represents the fraction of initially detected
vulnerable samples successfully evaded within $B$ queries.
These values are computed retrospectively from attack runs
with a maximum budget of $B{=}500$ queries per sample.


\noindent \textbf{Finding 1: Early gains with diminishing returns.}
For LineVul, ASR reaches 21.2\% at $B{=}100$ and plateaus
at 31.3\% by $B{=}400$ (Figure~\ref{fig:budget}).
This corresponds to approximately 68\% of its final successful evasions being identified within the first 100 queries. Further increases in the query budget yield diminishing improvements.

\noindent \textbf{Finding 2: Query efficiency varies across detection models.}
ReVeal and IVDetect reach their final observed ASRs of 8.5\%
and 5.7\% by $B{=}200$ and $B{=}250$, respectively, with no
further improvements through $B{=}500$. In contrast,
GraphCodeBERT continues improving up to $B{=}500$, reaching
15.3\% ASR (Figure~\ref{fig:budget}). These results indicate
that the query budget needed to achieve successful evasion
varies across detection models.

\begin{figure}[t]
\centering
\includegraphics[width=\linewidth]{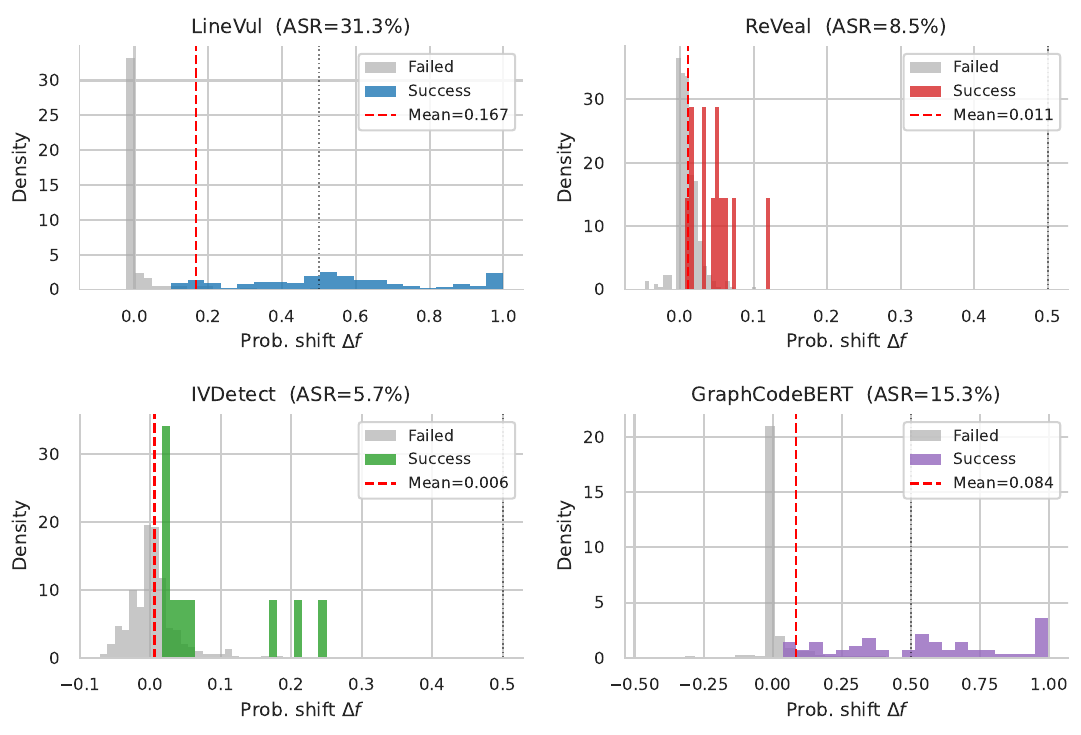}
\caption{Probability-shift distributions across attack attempts
for all models. Light bars indicate failed attempts, colored bars indicate
successful attacks, and dashed lines represent mean shifts.}
\label{fig:probshift-app}
\end{figure}

Figure~\ref{fig:probshift-app} presents the distributions of
prediction-score shifts $\Delta f = f(c)-f(\hat{c})$ across
attack attempts on the test set. For LineVul, failed
attempts cluster near zero, while successful attacks exhibit
larger score reductions. ReVeal and IVDetect show predominantly
small shifts, consistent with their lower ASRs. GraphCodeBERT
exhibits a wider range of positive shifts, with fewer successful
evasions than LineVul.\\


\noindent\fcolorbox{cyan!50!black}{cyan!15}{
\small
\parbox{0.97\linewidth}{\textbf{RQ4 Summary.} Within the evaluated $B{=}500$ query budget, \sys{} achieves a substantial portion of its successful evasions at lower budgets, with model-dependent convergence patterns and diminishing returns as the budget increases. }}


\subsection{RQ5: Defensibility}
\label{sec:defense}
Having evaluated \sys{}'s evasion effectiveness, we
examine whether its taint-guided constraints can also
support adversarial defense. We compare three established
defense adaptations (D1--D3)~\cite{madry2018pgd,
deng2023understandingimprovingensembleadversarial,
cohen2019randomized}, an input-normalization baseline
(D4)~\cite{s25061816}, and our \textit{proposed defense} \textbf{(D5)}.
All defenses are evaluated against previously generated
\sys{} variants using LineVul on the same test
set, where the undefended ASR is 31.3\%.

Table~\ref{tab:defense} summarizes the defense evaluation results. 

\begin{table}[h]
\caption{Defense evaluation against \sys{} using LineVul on the
same test set. ASR denotes residual attack success rate,
Drop denotes ASR reduction in percentage points (pp),
Det.\ denotes adversarial detection rate, and FP denotes
false positive rate.}
\label{tab:defense}
\centering
\footnotesize
\begin{tabular}{lccccc}
\toprule
\textbf{Defense} & \textbf{ASR} & \textbf{Drop} & \textbf{Det.} & \textbf{FP} & \textbf{F1} \\
                 & \textbf{(\%)} & \textbf{(pp)} & \textbf{(\%)} & \textbf{(\%)} & \textbf{(\%)} \\
\midrule
No defense        & 31.3 & ---  &  0.0 &  0.0 & --- \\
D1: Adv.\ Training&  1.5 & 29.8 & 95.2 & 20.6 & 88.2 \\
D2: Ensemble      &  1.0 & 30.3 & 96.8 & 24.6 & 87.5 \\
D3: Rand.\ Trans.\ Smoothing & 0.7 & 30.6 & 97.6 & 26.2 & 87.2 \\
D4: Input Norm.   & 14.9 & 16.4 & 52.4 &  5.6 & 66.3 \\
\rowcolor{green!15}
D5: PDG-Taint     &  3.2 & 28.1 & 89.8 &  4.0 & \textbf{92.7} \\
\bottomrule
\end{tabular}
\end{table}

\noindent\textbf{D1: Adversarial Training.}
D1 adapts adversarial training~\cite{madry2018pgd}
to source code by retraining the detector for three additional epochs
using a 30\% mixture of \sys{} adversarial variants and clean training
samples. It reduces residual ASR to 1.5\%, achieving 95.2\% detection
but incurring a 20.6\% false positive rate.

\noindent\textbf{D2: Ensemble Detection.}
D2 combines the four detection models through soft voting by
averaging their prediction scores and classifying a function as
vulnerable when the mean score exceeds 0.5. It achieves 1.0\%
residual ASR and 96.8\% detection but incurs a 24.6\% FP rate.

\noindent\textbf{D3: Randomized-Transformation Smoothing.}
D3 adapts randomized smoothing~\cite{cohen2019randomized}
to source code. For each input, we generate 25 variants using
randomly sampled sequences from the 18-transform library and
aggregate their predictions through majority voting. D3 achieves
the lowest residual ASR (0.7\%) but the highest FP rate (26.2\%).
Since these perturbations involve discrete structural transformations
rather than Gaussian noise, we do not claim certified robustness.

\noindent\textbf{D4: Input Normalization.}
D4 applies AST canonicalization~\cite{s25061816} to remove
surface-level perturbations. It achieves a relatively low FP rate
(5.6\%) but leaves 14.9\% residual ASR, indicating that
normalization alone does not fully mitigate structural evasion.





\noindent\textbf{D5: PDG-Taint Detection Model (Proposed).}
Unlike D1--D4, D5 explicitly leverages the taint-guided partition used by \sys{}. Since \sys{} restricts transformations to the safe region $\mathcal{S}$ while preserving the taint region $\mathcal{T}$, we hypothesize that adversarial variants exhibit
detectable structural differences between these regions.
D5 is designed to capture these differences.

D5 extracts structural anomaly features separately from
$\mathcal{T}$ and $\mathcal{S}$, along with concentration ratios
and whole-function calibration features. The resulting
52-dimensional feature vector is classified using a three-layer
MLP~\cite{lin2024mlp}. D5 is trained as a binary classifier,
with adversarial variants as positive samples and clean vulnerable
functions as negative samples. To prevent data leakage,
samples are grouped by their original functions, ensuring
that variants derived from the same function do not appear
across different splits. The classification threshold is
selected by maximizing F1 on the validation set and fixed
before evaluation on the held-out test set.

D5 achieves 89.8\% detection, 3.2\% residual ASR, and
4.0\% FP, yielding the highest F1 (92.7\%) among the
evaluated defenses.\\

\noindent\fcolorbox{cyan!50!black}{cyan!15}{
\parbox{0.97\linewidth}{
\small
\textbf{RQ5 Summary.}
D1--D3 achieve lower residual ASRs but incur substantially higher
false positive rates, while D4 provides limited protection against
structural evasion. The proposed D5 achieves 89.8\% detection,
3.2\% residual ASR, and 4.0\% false positives, yielding the
highest F1 (92.7\%) among the evaluated defenses. 
}}

\section{Case Study: CVE-2016-5180}
\label{sec:casestudy}

To illustrate \sys{} in practice, we examine a real-world
vulnerability and trace the attack through taint analysis,
structural transformation, and post-hoc validation.

We consider CVE-2016-5180 in the \texttt{c-ares} library (CWE-122:
heap-based buffer overflow)~\cite{cve2016_5180_redhat}.
The vulnerable function reads lines from a file and dynamically
resizes a buffer within a loop, potentially leading to unsafe
memory operations. LineVul assigns the original function a
vulnerability score of 0.913, above the 0.5 detection threshold.
\sys{} aims to reduce this score below the threshold while
preserving the vulnerability-relevant computation. We select
LineVul because it exhibits the highest ASR among the
evaluated detection models.

\noindent\begin{minipage}{\columnwidth}
\vspace{0.2cm}
\textbf{Before \sys{} (score: 0.913):}
\begin{lstlisting}
static int ares__read_line(FILE *fp, char **buf,
                           size_t *bufsize) {
  char *np;
  size_t len;
  if (*bufsize == 0) {
    *buf = malloc(256); *bufsize = 256;
  }
  while (fgets(*buf+(*bufsize-256), 256, fp)!=NULL){
    len = strlen(*buf);
    if ((*buf)[len-1] == '\n') break;
 /* vulnerability-relevant realloc statement */
    np = realloc(*buf, *bufsize + 256);
    if (!np) return ARES_ENOMEM;
    *buf = np; *bufsize += 256;}
 /* Remaining original function body omitted.*/}
\end{lstlisting}
\end{minipage}

\medskip
\noindent\textbf{Transforms Applied.}
\sys{} applies three transformations: T5 (pointer aliasing),
T10 (opaque predicate), and T15 (dead computation).
The resulting variant passes both structural preservation
checks and differential testing, providing evidence that
the protected statements remain unchanged and the
original and transformed functions produce matching
outputs on the tested inputs.

\noindent\begin{minipage}{\columnwidth}
\vspace{0.1cm}
\textbf{After \sys{} (score: 0.241):}

\begin{lstlisting}
static int ares__read_line(FILE *fp, char **buf,
                           size_t *bufsize) {
  char *np; size_t len;
  volatile int __sp_dead = 0; /* T15: dead computation */
  if ((1 | 0) != 0) {     /* T10: opaque-predicate transformation */
    if (*bufsize == 0) {
     *buf = malloc(256); *bufsize = 256;}
  }
  char *cursor = *buf + (*bufsize - 256); /* T5: pointer aliasing */
  while (fgets(cursor, 256, fp) != NULL) {
    __sp_dead += 0;
    len = strlen(*buf);
    if ((*buf)[len - 1] == '\n') break;
  /* vuln-relevant realloc statement preserved */
    np = realloc(*buf, *bufsize + 256);
    if (!np) return ARES_ENOMEM;
    *buf = np; *bufsize += 256;
    cursor = *buf + (*bufsize - 256);}
  /* Remaining original function body omitted.*/}
\end{lstlisting}
\end{minipage}
The LineVul score decreases from 0.913 to 0.241, crossing
the 0.5 detection threshold. The transformations alter
control-flow, pointer aliasing, and dead-code structure
outside the identified vulnerability-relevant region,
while leaving the protected \texttt{realloc()} statement
unchanged. This case illustrates how \sys{} can induce
detector evasion through structural changes outside
the protected region.


\section{Discussion}
\label{sec:discussion}
Results across RQ1--RQ5 demonstrate that structural
transformations outside identified vulnerability-relevant
regions can affect ML-based vulnerability detectors.
\sys{} restricts transformations to the safe region
$\mathcal{S}$ while protecting the identified
vulnerability-relevant region $\mathcal{T}$, achieving
evasion against both transformer- and graph-based models.
Effectiveness varies across datasets and models, with
LineVul ASR ranging from 23.4\% on BigVul to 69.9\%
on Devign. These results highlight the importance of
evaluating adversarial robustness across multiple
datasets and detection architectures.

Structural and token-level attacks exhibit different
strengths. \sys{} achieves the highest ASR across all
four datasets for LineVul and GraphCodeBERT, whereas
ALERT consistently outperforms it on ReVeal and
IVDetect, albeit with higher query costs. Cross-model
transfer reaches 57.1\% without target-model feedback
and is strongly direction-dependent. CWE-level analysis
on LineVul further reveals differences in susceptibility
across vulnerability classes, while query-budget analysis
shows model-dependent convergence and diminishing
returns. Together, these findings suggest that evasion
effectiveness depends on the attack strategy, vulnerability
class, and target model.

The taint-guided constraint also informs defense design.
We hypothesize that restricting transformations to
$\mathcal{S}$ introduces detectable structural differences
between $\mathcal{S}$ and $\mathcal{T}$. Our proposed
defense (D5) exploits this signal, achieving 89.8\%
detection, 4.0\% false positives, and the highest F1
(92.7\%) among the evaluated defenses against previously
generated \sys{} adversarial variants.

\section{Threats to Validity}
\noindent\textbf{Internal Validity.} Our results may be influenced by the selected transformation
operators, genetic-search configuration, and detection thresholds.
Although transformations are restricted to the safe region
$\mathcal{S}$, risks to program behavior and vulnerability
preservation remain. We assess these risks through three
post-hoc checks. Protected-region identity and edit legality
provide structural preservation evidence by verifying that
protected statements remain unchanged and edits stay outside
$\mathcal{T}$. Differential testing provides additional
behavioral evidence where feasible, although fewer than
1\% of candidates yield conclusive results because the
benchmark functions lack complete project dependencies
and execution contexts.

\smallskip
\noindent\textbf{External Validity.}
Our evaluation covers four established C/C++ vulnerability
datasets and four detection models, including transformer-
and graph-based architectures. However, the findings may
not generalize to other programming languages, datasets,
detection architectures, or deployment environments.
Furthermore, \sys{}'s effectiveness may depend on the
vulnerability distribution and the amount of code available
outside the vulnerability-relevant region.
Our baseline comparisons are also limited to the selected
attack methods under a common evaluation protocol.

\smallskip
\noindent\textbf{Construct Validity.}
We use ASR, average oracle queries (AvgQ), and transfer
ASR to evaluate attack effectiveness, query cost, and
transferability, respectively. However, ASR measures
threshold-based evasion and does not independently establish
vulnerability preservation. Our defense evaluation also
uses previously generated adversarial variants and does
not assess robustness against adaptive attackers.




\section{Ablation Study}
\label{sec:ablation}

We evaluate the contribution of individual \sys{} components
through single-factor ablation on a 500-sample subset of the test set using LineVul. Each variant removes one component from the full system. Table~\ref{tab:ablation} reports ASR and average query count (AvgQ), with $\Delta$ denoting the ASR change relative to the full system, which achieves 32.0\% ASR. 

\begin{table}[h]
\caption{Single-factor ablation results for \sys{} on LineVul.}
\label{tab:ablation}
\centering
\footnotesize
\begin{tabular}{lccc}
\toprule
\textbf{Configuration} & \textbf{ASR} & \textbf{AvgQ} & \textbf{$\Delta$} \\
 & \textbf{(\%)} & & \textbf{(pp)} \\
\midrule
Full \sys{}              & \textbf{32.0} & 377 & --- \\
w/o loop (T1--T4)        & 33.2 & 364 & $+$1.2 \\
w/o pointer (T5--T8)     & 30.8 & 369 & $-$1.2 \\
\rowcolor{yellow!20} w/o control-flow (T9--T13)& 23.0 & 406 & \textbf{$-$9.0} \\
w/o dead code (T14--T18) & 30.0 & 375 & $-$2.0 \\
w/o genetic (random)     & 29.8 & 363 & $-$2.2 \\
w/o PDG taint            & 30.4 & 376 & $-$1.6 \\
\bottomrule
\end{tabular}
\end{table}

\noindent \textbf{Finding 1: Control-flow transformations contribute most
to evasion effectiveness.}
Removing control-flow transformations (T9--T13) produces the
largest ASR reduction ($-$9.0\,pp), from 32.0\% to 23.0\%
(Table~\ref{tab:ablation}). This indicates that control-flow
transformations, including opaque predicates and dead branches,
play a major role in successful evasion against LineVul.

\smallskip
\noindent \textbf{Finding 2: More transformations do not necessarily
improve evasion.}
Removing loop transformations (T1--T4) increases ASR by
1.2\,pp, from 32.0\% to 33.2\%. This suggests that expanding
the transformation space does not always improve evasion
effectiveness and that certain transformations may interfere
with the search for successful variants.

\smallskip
\noindent \textbf{Finding 3: Genetic search provides modest ASR gains
over random sampling.}
Replacing genetic search with random sampling reduces ASR
from 32.0\% to 29.8\%, a decrease of 2.2\,pp.
However, random sampling also requires fewer average queries
(363 versus 377). These results indicate a modest improvement
in evasion effectiveness from genetic search, without
demonstrating an advantage in average query cost.

\smallskip
\noindent \textbf{Finding 4:  Taint constraints have a modest impact on ASR.}
Removing the PDG-based taint constraint reduces ASR by
1.6\,pp, from 32.0\% to 30.4\%. The constraint is designed
to restrict transformations to the safe region $\mathcal{S}$,
although its effect on vulnerability preservation is not
directly measured in this ablation.


\smallskip
\noindent\fcolorbox{cyan!50!black}{cyan!15}{
\small
\parbox{0.97\linewidth}{
\textbf{Ablation Summary.}
Control-flow transformations contribute most to evasion
effectiveness, while genetic search provides modest ASR gains
over random sampling. The PDG-based taint constraint has
a modest effect on ASR and serves to restrict transformations
to the safe region $\mathcal{S}$.
}}

\section{Related Work}
\label{sec:related}

\noindent \textbf{Adversarial Transformations of Source Code.} Prior work has demonstrated that adversarial transformations of source code can alter code-model predictions. Zhang et al.\ introduced MHM~\cite{zhang2020generating}, which uses Metropolis--Hastings
sampling to generate adversarial code examples. Yang et al.\
proposed ALERT~\cite{yang2022natural}, which employs
identifier renaming and search-based optimization.
Bielik and Vechev~\cite{applis2021adversarial} further
investigated adversarial robustness in code models.
Collectively, these studies show that manipulating code
representations can alter model predictions. Unlike
these general-purpose approaches, \sys{} explicitly
restricts transformations to regions identified as
outside vulnerability-relevant code.

Table~\ref{tab:system_comparison} summarizes the attack
strategies and key design characteristics of MHM, ALERT,
and \sys{}.

\begin{table}[h]
\centering
\caption{Comparison of attack strategies and primary
design characteristics.}
\label{tab:system_comparison}
\scriptsize
\setlength{\tabcolsep}{4pt}
\begin{tabular}{ >{\centering\arraybackslash}m{0.19\linewidth}
    >{\centering\arraybackslash}m{0.31\linewidth}
    >{\centering\arraybackslash}m{0.36\linewidth}}
\toprule
\textbf{Method} & \textbf{Attack Strategy}
& \textbf{Key Characteristic} \\
\midrule
MHM~\cite{zhang2020generating}
& Identifier substitution
& Metropolis--Hastings sampling \\

ALERT~\cite{yang2022natural}
& Identifier renaming
& Genetic search optimization \\

\rowcolor{blue!15}
\textbf{\sys{}}
& Taint-constrained structural transformations
& Independent post-hoc preservation checks \\
\bottomrule
\end{tabular}
\end{table}




\noindent \textbf{Adversarial Attacks on Vulnerability Detectors.} Recent studies have developed attacks specifically against
vulnerability detectors. AdVul~\cite{advul2024} investigates
functionality-preserving adversarial modifications, while
EaTVul~\cite{liu2024eatvul} combines ChatGPT-generated
adversarial code with fuzzy genetic search. More recently,
HogVul~\cite{yang2026hogvul} integrates lexical and syntactic
perturbations through PSO-based optimization. These methods
demonstrate different strategies for evading vulnerability
detectors. In contrast, \sys{} explicitly constrains
transformations using a taint-guided partition and independently
evaluates protected-region identity, edit legality, and
behavioral consistency through post-hoc validation.

\smallskip
\noindent \textbf{Semantics-Preserving Transformations and Code Obfuscation.} Prior work has explored transformations that alter program representations while aiming to preserve semantics. Collberg et al. \cite{collberg2012tigress} presented a taxonomy of code obfuscation, while Junod et al. \cite{junod2015obfuscator} introduced Obfuscator-LLVM. Li et al. \cite{li2022semanticpreservingadversarialcodecomprehension} studied semantic-preserving transformations for code comprehension, and Yang et al. \cite{yang2023semanticpreservingadversarialtextattacks} investigated semantics-preserving adversarial attacks on text models. Building on these foundations, ShadowPatch targets vulnerability detection and employs protected-region identity, edit legality, and differential testing as independent post-hoc preservation checks.

\smallskip
\noindent \textbf{Search-Based Program Transformation and Software Security.} Genetic and heuristic search techniques have been applied to program modification and security testing \cite{alzantot2018genetic}. GenProg uses genetic programming for automated program repair \cite{legoues2012genprog}, while Chaleshtari et al. propose AIM, which uses a genetic algorithm to minimize test inputs for metamorphic security testing \cite{chaleshtari2024aim}. Ladisa et al. provide a taxonomy of attacks on open-source software supply chains \cite{ladisa2023taxonomy}. In contrast, ShadowPatch applies genetic search to vulnerability-region-constrained transformations and uses post-hoc checks to assess code preservation and detector robustness.

\section{Conclusion \& Future Work}
\label{sec:conclusion}

We presented \sys{}, a taint-guided structural evasion
framework that restricts transformations to the safe
region $\mathcal{S}$ while protecting the identified
vulnerability-relevant region $\mathcal{T}$. Across four
detection models and four datasets, \sys{} achieves up to
69.9\% ASR, with approximately 85\% of generated variants
satisfying both structural preservation checks.
Effectiveness varies across models and datasets, while
cross-model transfer reaches 57.1\% ASR without
target-model queries. Building on the same taint-guided
partition, our proposed defense (D5) achieves 89.8\%
detection, 4.0\% false positives, and the highest F1
(92.7\%) among the evaluated defenses. These findings
highlight both the susceptibility of vulnerability
detectors to constrained structural transformations
and the potential of taint-aware adversarial defense.
\indent Future work will investigate adaptive attacks against
D5 and extend the evaluation to broader transformation
strategies, programming languages, datasets, and
detection architectures.

\section*{Acknowledgment}
ChatGPT (OpenAI) was used to assist with the ShadowPatch framework implementation. The authors reviewed and tested the AI-assisted code and take full responsibility for the implementation and experimental results.

\bibliographystyle{IEEEtran}
\bibliography{references}
\clearpage

\end{document}